\documentclass[showpacs,aps,prb,floatfix,reprint,superscriptaddress,citeautoscript,nofootinbib]{revtex4-2}
\usepackage{amssymb,amsfonts,amsmath}
\usepackage{graphicx}
\usepackage{verbatim}
\usepackage[utf8]{inputenc}
\usepackage[T1]{fontenc}
\usepackage{soul,xcolor,colortbl}
\usepackage{multirow}
\usepackage{bm}
\usepackage{array}
\usepackage{chemmacros}
\usepackage{color}
\usepackage{hyperref} \hypersetup{colorlinks=true,citecolor=blue,linkcolor=blue,urlcolor=blue}
\usepackage{mdframed}
\usepackage{longtable}
\usepackage{enumitem}
\usepackage{booktabs}
\usepackage{lipsum}
\usepackage{orcidlink}
\usepackage{paralist}
\usepackage{listings}
\usepackage{siunitx}
\usepackage{float}

\makeatletter \renewcommand\frontmatter@abstractwidth{\dimexpr\textwidth\relax} \makeatother

\def\MEMS{\footnotesize Department of Mechanical Engineering and Materials Science, Duke University, Durham, NC 27708, USA}
\def\CEM{Center for Extreme Materials, Duke University, Durham, NC 27708, USA}

\usepackage{booktabs}
\usepackage{algpseudocode}

\newcommand{\Z}{\mathbb{Z}}
\newcommand{\word}[1]{\texttt{#1}}

\begin{document}

\title{Derivative structure enumeration using toroidal necklaces}
\author{Richard H. Taylor\,\orcidlink{0009-0005-9996-0320}}\email[]{richard.taylor@duke.edu}\affiliation{\MEMS}\affiliation{\CEM}
\author{Stefano~Curtarolo\,\orcidlink{0000-0003-0570-8238}}\affiliation{\MEMS}\affiliation{\CEM}

\begin{abstract}
\noindent In this article, we present an algorithm that generates derivative superstructures directly, without storing the structures already found. Extending the approach of Hart and Forcade we identify the sites of a superlattice with the elements of a finite abelian group $G$, obtained from the Smith normal form---derivative structures then correspond to symmetry-distinct labelings of $G$. Geometrically, $G$ is a discrete torus, a product of cycles. We observe that the sites can be read column by column around the longest cycle, of length $m$. A labeling thus becomes a word of length $m$, with one letter per column---each letter being the species labels of its column. Translations along the shorter cycles act on every letter by the same permutation so that every translation becomes a cyclic shift (a rotation) of the word combined with a letterwise map. Finally, canonical labelings are identified as Lyndon words, standard representatives of necklaces, over an alphabet of columns. An extension of the Fredricksen--Kessler--Maiorana (FKM) necklace algorithm produces each structure once, leaving only a test for each remaining point operation. The method correctly reproduces the counts tabulated by Hart and Forcade, yet it uses computer memory that does not grow with the number of structures. The method allows efficient enumerations even at compositions previously difficult to handle. The algorithm is provided as an open-source Python package, \texttt{necklace-enum}.
\end{abstract}

\maketitle

\section{Introduction}

A derivative structure~\citep{Buerger1947,Hart2008} is a supercell of a parent lattice with one of $k$ kinds of atom on each site. Complete lists of these structures, up to symmetry, underlie cluster-expansion studies of alloys~\citep{Sanchez1984,vandeWalle2002}, the generation of special quasirandom structures~\citep{Zunger1990}, and statistical-informed partition functions for disordered systems~\citep{afloworg_web_2022,aflow4}. Derivative structures supply most of the {\it usual suspects} considered as {\it sampled-state} candidates. Thus, their complete enumeration is of practical importance in the computational development for new materials.

The standard enumeration algorithm is that of~Hart and Forcade (H--F)~\cite{Hart2008}, extended to multilattices~\citep{Hart2009}, fixed compositions~\citep{Hart2012} and large configuration spaces, through a tree search pruned by symmetry~\citep{Morgan2017}, and later complemented by decision diagrams~\citep{Shinohara2020}. The H--F algorithm is implemented in \texttt{enumlib}~\citep{enumlib} and icet~\citep{Angqvist2019}.

The central idea of the H--F algorithm is algebraic: the Smith normal form of a superlattice identifies sites with a finite abelian group $G$. Translations become additions in $G$ and point operations become automorphisms of $G$ (relabelings of its elements that respect this addition). This allows the equivalence between a derivative structure and a set of labelings $G\to\{0,\dots,k-1\}$ related by symmetry. Duplicates are removed by permuting group elements and comparing every labeling to a stored list.

Hart and Forcade~\cite{Hart2008} showed that the running time grows roughly linearly with the number of structures found. However, because the computational work is done per labeling, all $k^n$ labelings of each Smith normal form are generated and stored in a table. Consequently, the memory of the 2008 algorithm grows as $k^n$. At fixed composition, the symmetry-pruned tree search of~Morgan et~al.~\cite{Morgan2017} avoids this table.

Here we note additional structure embedded in $G$, and utilize this structure to make a connection with an established toolbox within combinatorial theory. Key is the observation that the Smith normal form writes $G$ as a product of three cycles, $\Z_{d_1}\oplus\Z_{d_2}\oplus\Z_m$, of lengths $d_1$, $d_2$ and $m$, each dividing the next, so that $m$ is the longest. Each site of the supercell then has an address $(g_1,g_2,g_3)$, with $g_1$, $g_2$ and $g_3$ counted modulo $d_1$, $d_2$ and $m$, and moving by a lattice vector adds to the address component by component. Grouping the sites by $g_3$ divides $G$ into $m$ columns, each holding $d_1d_2$ sites in the same arrangement, and a step along the long cycle carries each column to the next.

We may read a labeling column by column and associate the species labels with a word, Figure~\ref{fig:words}(a). Translations rotate the word and permute the entries of every letter in the same way, so the canonical words are specifically Lyndon words (words strictly smaller than all of their rotations, and the standard representatives of necklaces). Derivative-structure enumeration therefore becomes a close relative of necklace enumeration, a well-studied subject of combinatorics~\citep{Fredricksen1978,Ruskey1992,Sawada2001,Sawada2003}. Most pertinent are algorithms for necklaces that generate the canonical words directly without reference to a stored dictionary. Such a generator needs memory that does not depend on the number of structures, and would allow for larger structure generation than previous methods.

Section~\ref{sec:setup} restates the setup of Hart and Forcade, using their own example. Section~\ref{sec:words} develops the word picture, Section~\ref{sec:gen} the generation algorithm, and Section~\ref{sec:results} its verification and performance. Section~\ref{sec:disc} discusses the open questions and opportunities that the connection raises.

\section{Superlattices and quotient groups}
\label{sec:setup}

Here we follow the notation of~Hart and Forcade~\cite{Hart2008}. A superlattice of index $n$ of the parent lattice $A$ has the basis $AH$, where $H$ is an integer matrix in Hermite normal form (HNF) with $\det H=n$. Its Smith normal form (SNF) is given by $D=PHQ=\mathrm{diag}(d_1,d_2,d_3)$, with $d_1\mid d_2\mid d_3$ and the map
\begin{equation}
g(z)=Pz \bmod D\ \in\ G=\Z_{d_1}\oplus\Z_{d_2}\oplus\Z_{d_3}
\label{eq:map}
\end{equation}
assigns every lattice point $z$ to one of the $n$ sites of the supercell. Together, these form the group $G$. A \emph{labeling} $\lambda:G\to\{0,\dots,k-1\}$ places an atom of type $\lambda(g(z))$ at each lattice point $z$.

We consider two labelings as describing the same crystal when they are related by a translation $t\in G$ or by a point operation $R$ of the parent lattice that maps the superlattice onto itself. Labelings that are related by a permutation of the atom types may also (optionally) be considered as describing an equivalent structure. Labelings that are left unchanged by a nonzero translation are periodic in a smaller cell, and these are excluded. The so-called derivative structures of the superlattice are then the orbits of the remaining labelings under the set of symmetry operations. Our notation will be to write $\mathcal{R}$ for the point operations, $\mathcal{E}$ for the label exchanges and $\mathcal{G}$ for the group generated by the translations, $\mathcal{R}$ and $\mathcal{E}$.

\begin{figure}[t]
\centering
\includegraphics[width=\columnwidth]{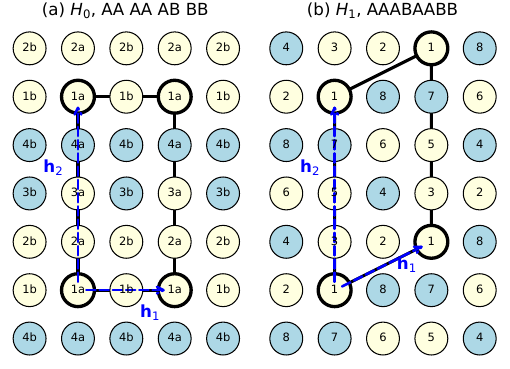}
\caption{\label{fig:square}Two index-8 superlattices of the square lattice from~Hart and Forcade~\cite{Hart2008}, decorated by a word (Section~\ref{sec:words}). $H_0$ has a quotient group of two cycles, so each letter spans two sites, while $H_1$ has a cyclic quotient group of order 8.}
\end{figure}

\section{Labelings as words on a torus}
\label{sec:words}

\begin{figure}[t]
\centering
\includegraphics[width=\columnwidth]{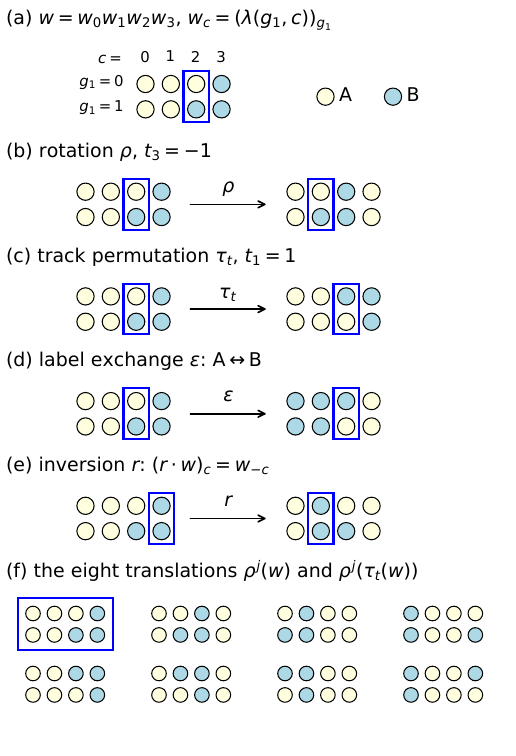}
\caption{\label{fig:words}Example quotient group $\Z_2\oplus\Z_4$ of $H_0$ read as a word. (a) The torus of two tracks ($g_1$) and four columns ($c$), decorated as in Figure~\ref{fig:square}(a) (each horizontal row of atoms there is drawn here as a column). Each column is one letter, and column 3 wraps around to column 0. The letters are ordered \word{AA}$<$\word{AB}$<$\word{BA}$<$\word{BB}. (b)--(d) A rotation (translation along the long cycle), a track swap $\tau_t$ (translation along the short cycle) and a label exchange. (e) Inversion, which reads the word backwards from $w_0$, $(r\cdot w)_c=w_{-c}$, with $\nu$ the identity for two tracks. (f) The eight translated copies of the word, with the canonical word boxed.}
\end{figure}

Let $G=\Z_{d_1}\oplus\Z_{d_2}\oplus\Z_m$ with $m=d_3$, and $a=d_1d_2=n/m$. Geometrically, $G$ is a torus of $a$ tracks running around $m$ columns (when $G$ is cyclic there is a single track), Figure~\ref{fig:words}(a), and its labelings up to translation are toroidal necklaces, the multidimensional necklaces of~Adamson et~al.~\cite{Adamson2021}. We call $g_3$ the \emph{column} and $(g_1,g_2)$ the \emph{track} of a site, and number the sites column by column,
\begin{equation}
f(g)=g_3\,a+(g_1d_2+g_2),\qquad 0\le f<n.
\label{eq:colmajor}
\end{equation}

A labeling becomes a word $w=w_0w_1\cdots w_{m-1}$ whose letter $w_c$ comprises the labels $\lambda(g_1,g_2,c)$ of column $c$, in track order, Figure~\ref{fig:words}(a). Because each column holds $a$ sites and each site is one of $k$ species, there are $k^a$ possible letters.

A lattice translation modulo the superlattice acts on the word in two ways. Writing the translation as $t=(t_1,t_2,t_3)$, component $t_3$ moves every column along the long cycle and $(t_1,t_2)$ moves the column entries between tracks by the permutation $\tau_t:(g_1,g_2)\mapsto(g_1+t_1,\,g_2+t_2)$. Translating the crystal by $t$ therefore gives the labeling $\lambda(\cdot-t)$, whose word is
\begin{equation}
w'_c=\tau_t\bigl(w_{c-t_3}\bigr),\qquad c\in\Z_m.
\label{eq:shift}
\end{equation}
A step along the long cycle shifts (rotates) the word, and a step along the shorter cycles applies one fixed permutation to every letter, Figure~\ref{fig:words}(b,c). This construction, which relies on labeling sites by their SNF addresses, casts the problem as one of necklace combinatorics. Likewise, a label exchange (or swap of chemical elements) acts letter by letter, Figure~\ref{fig:words}(d).

We define a \emph{letterwise map}, $\pi$, as an operation that acts uniformly on the letters of the word. For example, in $H_0$ the track swap maps \word{AB} into \word{BA}, \word{AA} into \word{AA}, and \word{BB} into \word{BB}. Thus, the track swap is a letterwise map exchanging the characters in the letters themselves. Because there are $a$ track permutations and $|\mathcal{E}|$ label exchanges, there are $a|\mathcal{E}|$ possible letterwise maps. Every translation of the crystal, together with any label exchange, is a letterwise map followed by a cyclic rotation $\rho^j$, where $\rho$ moves every letter one place to the left, $(\rho w)_c=w_{c+1}$, so that $\rho^j$ is the translation $t=(0,0,-j)$.

A word is a \emph{Lyndon word} (i.e., ``standard lexicographic sequence'') if it is strictly smaller than all of its nontrivial rotations~\citep{Shirshov1953,Lyndon1954}. The canonical word of a structure is the smallest of the words of all its copies, Figure~\ref{fig:words}(f). The rotations of a word are the words of its copies translated along the long cycle, so the canonical word is never larger than its rotations. It may also not be equal to another either, since then the labeling would be invariant under a translation and periodic in a smaller cell. Thus, the canonical word of every derivative structure is a Lyndon word over the column alphabet of its quotient group.

Of the $k^n$ words of length $m$, approximately $k^n/m$ are Lyndon words~\citep{Lothaire1983}. The reduced fraction $\sim1/m$ of words as candidates leads to the computational efficiency gains described later. At fixed composition and when $G$ is cyclic, we recover the fixed-content Lyndon words. Otherwise each letter is a column of several sites, and a given composition can be shared among the letters in several ways. Being a Lyndon word is a necessary but not sufficient condition, since a Lyndon word may still have a smaller image under a letterwise map or a point operation. The removal of these duplicates is addressed in Section~\ref{sec:gen}.

Every symmetry in $\mathcal{G}$ can be written as a point operation, then a translation, then a label exchange. As shown above, the latter two are a letterwise map followed by a cyclic shift. The canonical word (always a Lyndon word) of a structure is therefore
\begin{equation}
\min_{r\in\mathcal{R}}\ \min_{\pi,\,j}\ \rho^j\bigl(\pi(r\cdot w)\bigr),
\label{eq:orbitmin}
\end{equation}
where $\pi$ runs over the letterwise maps, $j$ over rotations, and the minimum is taken in dictionary order. Inversion acts on a word as a reversal followed by a letterwise map $\nu:(g_1,g_2)\mapsto(-g_1,-g_2)$. Thus, for the identity and inversion, the inner minimum can be enforced while the word is being generated, as described next. The remaining point operations are checked once each on the completed word.

\section{Generating canonical words}
\label{sec:gen}

We keep the outer loop of Hart and Forcade~\cite{Hart2008}. Superlattices of each index are listed using the HNF, reduced by the parent lattice point operations, and grouped by SNF. Superlattices with the same SNF share $G$, column order, and translations, and thus also share generated words. Accordingly, Algorithm~1 generates candidate words once for each SNF and composition and tests them for every superlattice with that form.

To avoid the memory-intensive storage of generated labelings at the level of the SNF, we take advantage of the structure-to-word toroidal bookkeeping described above followed by the well-known Fredricksen, Kessler and Maiorana (FKM) algorithm~\citep{Fredricksen1978,Fredricksen1986,Ruskey1992} to generate labelings. Our convention is to let letters be numbered from 1, $w=w_1w_2\cdots w_m$, as is customary for necklace algorithms. The FKM algorithm builds a word left to right and never places a letter that would let some rotation of the word become smaller. In this way, only candidates for the smallest spelling are built.

A newly placed letter is compared lexicographically with the letter $p$ positions earlier, where $p$ is the length of the longest Lyndon prefix. Generation starts at $t=1$ with $p=1$ and the dummy letter $w_0$ taken to be the smallest letter. Composition is imposed by counting the atoms still to be placed; site restrictions are imposed by skipping forbidden letters.

\textbf{A simple example:} consider words of length $m=4$ with the alphabet $\{0,1\}$. A completed word follows the form $w_1w_2w_3w_4$. Following the outline above, $t=1$, $p=1$, and $w_0 = 0$, the smallest letter. Generation thus begins with $0$, followed by $00\to000\to0000$, the first completed word. Since a Lyndon word must be smaller than each of its nontrivial cyclic shifts (rotations), the first completed word is not Lyndon and so it is discarded. Swapping the last letter with the other option in the alphabet gives $0001$, while still satisfying the condition that $w_t\geq w_{t-p}$. Generation continues thusly, leading to three Lyndon words of length 4 with a two-letter alphabet: $0001$, $0011$, and $0111$.

While FKM ensures that $w$ is the smallest word among its cyclic shifts, a canonical word must also be minimal over every letterwise image $\pi(w)$ and its cyclic shifts. We check these \emph{in situ} by comparing each newly generated string with images under $\pi$. In the event that an image is smaller, the new letter is rejected as well as every word beginning with the same prefix.

In general, point operations transform columns and tracks, but inversion is a special case that may be handled during generation. For Bravais parent lattices inversion is a symmetry of the superlattice (in contrast to multilattices addressed below). In word terms, it acts as a reversal followed by the letterwise map $\nu$ defined previously. As each letter is placed, a backward reading from the new letter combined with $\nu$ and all letterwise maps is compared with the word. If a smaller image arises, the branch is cut.

The remaining point-symmetry operations $r$ are tested on the completed word. The image $r\cdot w$ is formed under every letterwise map and read from every start position, and the word is rejected if any of these readings is smaller than $w$ (most start positions are ruled out at their first letter, since $w_1$ is the smallest letter of a Lyndon word). An image equal to $w$ implies that the structure has that symmetry, and the word is kept.

\begin{figure*}[t]
\centering
\begin{minipage}{0.86\textwidth}
\noindent\rule{\linewidth}{0.8pt}\\[-2pt]
\small\textbf{Algorithm 1.} Canonical generation for one Smith normal form and one composition. $\Pi$ is the set of nontrivial letterwise maps and $K=\{\pi\circ\nu\}$ the set of reversal maps. The search starts with \textsc{Gen}$(1,1,\emptyset,\emptyset)$, with $w_0$ set to the smallest letter. Act holds the active comparisons $(\pi,j)$ and Pend the reversed readings that equal the prefix so far. \textsc{Wrap} and \textsc{FinishReversal} finish these across the end of the word, and \textsc{TestPointOps} tests the remaining point operations and outputs the word for every superlattice that accepts it.\\[-6pt]
\noindent\rule{\linewidth}{0.4pt}
\begin{algorithmic}[1]
\Procedure{Gen}{$t,\,p,\,\mathrm{Act},\,\mathrm{Pend}$}
 \If{$t>m$}
  \If{$p=m$ \textbf{and} \Call{Wrap}{Act} \textbf{and} \Call{FinishReversal}{Pend}} \Call{TestPointOps}{$w$} \EndIf
  \State \Return
 \EndIf
 \For{each letter $\sigma\ge w_{t-p}$ that fits the remaining counts, in increasing order}
  \State extend every $(\pi,j)\in\mathrm{Act}$ and start $(\pi,t-1)$ for $\pi\in\Pi$: reject $\sigma$ if an image letter is smaller
  \State for $\kappa\in K$ compare $\kappa(\sigma)\kappa(w_{t-1})\cdots\kappa(w_1)$ with $w_1\cdots w_{t-1}\sigma$: reject if smaller, add to Pend if equal
  \If{$\sigma$ not rejected}
   \State $w_t\gets\sigma$; \Call{Gen}{$t+1$, ($p$ \textbf{if} $\sigma=w_{t-p}$ \textbf{else} $t$), surviving comparisons, updated Pend}
  \EndIf
 \EndFor
\EndProcedure
\end{algorithmic}
\noindent\rule{\linewidth}{0.8pt}
\end{minipage}
\end{figure*}

\emph{Multilattices}. In the case of multilattices, with $s$ sites per primitive cell (e.g., hcp, $s=2$), each supercell site is a pair $(i,g)$ of a basis site $i$ and a group element $g$. Translations act on $g$ alone, so each letter holds $s\,a$ entries. Otherwise, Algorithm~1 is unchanged.

Point operations can also exchange basis sites~\citep{Hart2009}, and thus, for multilattices, all point operations of the parent lattice compatible with the superlattice, including inversion, are tested on the completed word.

\emph{Degeneracy and Orbits}. Applications such as partial-occupation ensembles and partition functions rely on the degeneracy of the generated structures, $g\in \mathbb{Z}$. The symmetry tests above provide a direct way to read off the degeneracy values within the code. For a word that is kept, the operations whose image reproduces the word together with the identity define the symmetries that leave the structure unchanged.

By the orbit--stabilizer theorem, $g$ is then simply the product of the number of translations $n$ and point operations $|\mathcal{R}|$ of the parent lattice compatible with the superlattice, and of the allowed label exchanges $|\mathcal{E}|$, divided by the number of symmetries that leave the structure unchanged. As a matter of convention, point operations that permute the sites in the same way are counted once, both in $|\mathcal{R}|$ and among these symmetries.

\section{Verification and performance}
\label{sec:results}

\begin{table*}[t]
\centering
\caption{\label{tab:perf}Time (seconds, one core of an Apple M2) for each code to produce every structure, without label exchange. \emph{Count}: counting the structures without listing them. The present method lists the structures as integer arrays with one row per structure (\emph{Arrays}, \texttt{enumerate\_labelings}) or as objects without degeneracies (\emph{Objects}, \texttt{enumerate\_structures}). \emph{Speed-up}: time of the fastest of \texttt{enumlib}, \texttt{Enumlib.jl} and \texttt{dsenum} (listing) divided by \emph{Arrays}. $^\dagger$Output also includes the structures in which one of the elements is absent, 1--3\% more for the fcc ternaries, 30\% for the quaternary and 0.5\% for the hcp ternary. $>$1\,h: not finished within one hour.}
\small
\setlength{\tabcolsep}{3pt}
\begin{tabular}{lrrrrr|rrr|r}
\toprule
\emph{All times in seconds} & & & & \multicolumn{2}{c|}{dsenum} & \multicolumn{3}{c|}{\texttt{necklace-enum}} & \\
\cmidrule(lr){5-6}\cmidrule(lr){7-9}
Problem & Structures & \texttt{enumlib} & \texttt{Enumlib.jl} & Count & List & Count & Arrays & Objects & Speed-up\\
\midrule
fcc binary, all comp., $n=16$ & 95\,837 & 0.67 & 0.34 & 1.23 & 1.32 & \textbf{0.10} & \textbf{0.12} & \textbf{0.16} & 2.8\\
fcc binary, all comp., $n=20$ & 1\,715\,551 & 6.11 & 5.75 & 6.05 & 8.41 & \textbf{0.14} & \textbf{0.18} & \textbf{0.67} & 32\\
fcc binary, all comp., $n=24$ & 38\,517\,429 & 140.9 & 171.3 & 64.6 & 122.5 & \textbf{0.93} & \textbf{1.64} & \textbf{13.7} & 75\\
fcc ternary, all comp., $n=12$ & 713\,147 & 2.19$^\dagger$ & 0.36$^\dagger$ & 4.40 & 4.99 & \textbf{0.09} & \textbf{0.14} & \textbf{0.36} & 2.6\\
fcc ternary, all comp., $n=14$ & 4\,670\,898 & 11.9$^\dagger$ & 1.91$^\dagger$ & 11.0 & 17.8 & \textbf{0.12} & \textbf{0.18} & \textbf{1.25} & 11\\
fcc quaternary, all comp., $n=10$ & 723\,876 & 2.33$^\dagger$ & 0.32$^\dagger$ & 2.34 & 3.23 & \textbf{0.06} & \textbf{0.10} & \textbf{0.29} & 3.2\\
fcc 15:5, $n=20$ & 26\,199 & 0.82 & 1.13 & 2.91 & 2.92 & \textbf{0.10} & \textbf{0.11} & \textbf{0.11} & 7.5\\
fcc 24:8, $n=32$ & 22\,697\,848 & 203.0 & 1420 & 765.1 & 800.1 & \textbf{1.34} & \textbf{2.30} & \textbf{11.3} & 88\\
fcc 10:5:5, $n=20$ & 73\,095\,238 & 194.0 & $>$1\,h & 2175 & 2296 & \textbf{1.17} & \textbf{2.45} & \textbf{23.2} & 79\\
hcp binary, all comp., 24 sites & 33\,718\,390 & 178.1 & 87.8 & 9.90 & 59.7 & \textbf{3.00} & \textbf{7.10} & \textbf{34.1} & 8.4\\
hcp ternary, all comp., 16 sites & 49\,700\,010 & 242.9$^\dagger$ & 21.1$^\dagger$ & 16.3 & 86.8 & \textbf{5.59} & \textbf{11.7} & \textbf{61.7} & 1.8\\
\bottomrule
\end{tabular}
\end{table*}

\begin{table*}[t]
\centering
\caption{\label{tab:mem}Peak memory (GB, macOS peak memory footprint), same machine (24~GB of memory), for the problems of Table~\ref{tab:perf} and four larger ones. dsenum was measured while counting, which builds its decision diagram. \emph{Ratio}: peak memory of enumlib or Enumlib.jl divided by that of the present method when listing; ratios below 1 on small problems reflect the different start-up memory of the codes (Figure~\ref{fig:sweep}). $>$1\,h, $>$30\,min: not finished within that time; --: a code did not finish. $^a$Stopped by the operating system after 8~min, at a peak memory footprint of 130~GB. $^b$From the size sweep of Figure~\ref{fig:sweep} (enumlib 29\,min, Enumlib.jl 56\,min, largely from swap). $^c$Counting took 52\,min. $^d$From the size sweep of Figure~\ref{fig:sweep}, as arrays (12\,min); listing as objects takes more than 30\,min.}
\small
\setlength{\tabcolsep}{3pt}
\begin{tabular}{lrrrr|rr|rr}
\toprule
\emph{Peak memory in GB} & & & & & \multicolumn{2}{c|}{\texttt{necklace-enum}} & \multicolumn{2}{c}{Ratio} \\
\cmidrule(lr){6-7}\cmidrule(lr){8-9}
Problem & Structures & enumlib & Enumlib.jl & dsenum & List & Count & enumlib & Enumlib.jl\\
\midrule
fcc binary, all comp., $n=16$ & 95\,837 & 0.005 & 0.323 & 0.163 & \textbf{0.106} & \textbf{0.086} & 0.05 & 3.0\\
fcc binary, all comp., $n=20$ & 1\,715\,551 & 0.017 & 0.569 & 0.166 & \textbf{0.121} & \textbf{0.086} & 0.14 & 4.7\\
fcc binary, all comp., $n=24$ & 38\,517\,429 & 0.354 & 6.506 & 0.170 & \textbf{0.153} & \textbf{0.089} & 2.3 & 43\\
fcc ternary, all comp., $n=12$ & 713\,147 & 0.008 & 0.395 & 0.164 & \textbf{0.099} & \textbf{0.086} & 0.08 & 4.0\\
fcc ternary, all comp., $n=14$ & 4\,670\,898 & 0.032 & 1.145 & 0.172 & \textbf{0.102} & \textbf{0.086} & 0.31 & 11\\
fcc quaternary, all comp., $n=10$ & 723\,876 & 0.009 & 0.436 & 0.164 & \textbf{0.098} & \textbf{0.087} & 0.09 & 4.4\\
fcc 15:5, $n=20$ & 26\,199 & 0.019 & 0.398 & 0.163 & \textbf{0.094} & \textbf{0.087} & 0.20 & 4.2\\
fcc 24:8, $n=32$ & 22\,697\,848 & 51.0 & 17.11 & 0.216 & \textbf{0.171} & \textbf{0.086} & 298 & 100\\
fcc 10:5:5, $n=20$ & 73\,095\,238 & 0.766 & $>$1\,h & 0.593 & \textbf{0.148} & \textbf{0.086} & 5.2 & --\\
hcp binary, all comp., 24 sites & 33\,718\,390 & 0.799 & 5.381 & 0.166 & \textbf{0.145} & \textbf{0.086} & 5.5 & 37\\
hcp ternary, all comp., 16 sites & 49\,700\,010 & 1.397 & 8.982 & 0.169 & \textbf{0.115} & \textbf{0.095} & 12 & 78\\
fcc binary, all comp., $n=28$ & 509\,897\,374 & 3.338$^b$ & 77.74$^b$ & 0.230 & \textbf{0.157} & \textbf{0.086} & 21 & 495\\
fcc binary, all comp., $n=32$ & 9\,181\,330\,073 & $>$30\,min & $>$30\,min & 0.689$^c$ & \textbf{0.163}$^d$ & \textbf{0.088} & -- & --\\
fcc 44:4, $n=48$ & 887\,601 & 3.515 & 1.300 & 0.179 & \textbf{0.129} & \textbf{0.089} & 27 & 10\\
fcc 42:6, $n=48$ & 52\,020\,603 & out of memory$^a$ & $>$30\,min & $>$1\,h & \textbf{0.217} & \textbf{0.090} & -- & --\\
\bottomrule
\end{tabular}
\end{table*}

\begin{figure*}[t]
\centering
\includegraphics[width=\textwidth]{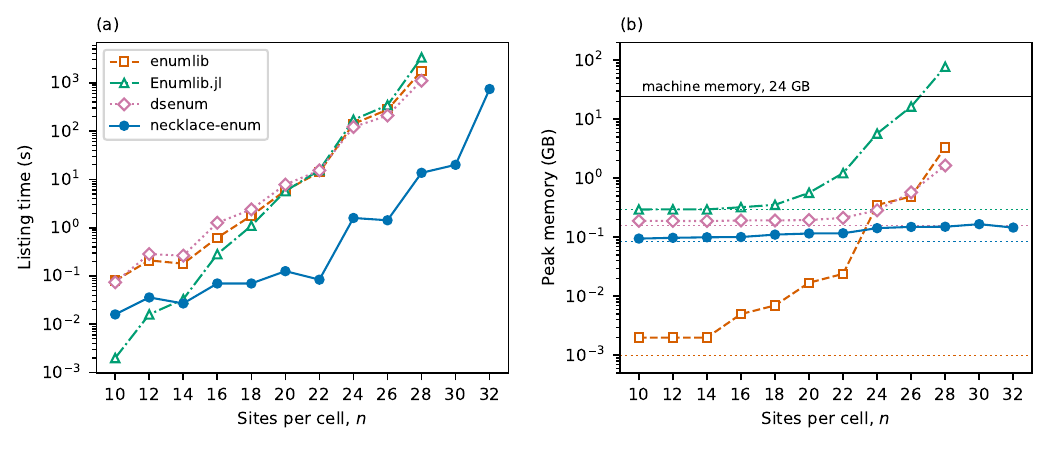}
\caption{\label{fig:sweep}Scaling with cell size for binary fcc over all compositions, without label exchange, from $n=10$ to 32 sites per cell (the present method alone at 30 and 32); same machine and protocol as Table~\ref{tab:perf}. (a)~Time to list every structure (the present method as integer arrays, one row per structure). (b)~Peak memory (macOS peak memory footprint); dashed lines mark each code's memory at start-up.}
\end{figure*}

Algorithm~1 is implemented in the open-source Python package \texttt{necklace-enum} (see Data availability), with the generator compiled by Numba~\citep{Lam2015}. We first verify that it finds every structure exactly once, then compare its speed and memory with existing codes.

Run on the same inputs, \texttt{necklace-enum} and \texttt{enumlib} give identical structure sets in 14 cases with 30\,517 structures, covering binary, ternary and quaternary fcc, binary bcc and simple cubic, binary and ternary hcp, and four fixed compositions, compared as crystals after conversion with enumlib's makeStr.py. \texttt{necklace-enum} also reproduces the counts tabulated by Hart and Forcade~\cite{Hart2008}, covering binary fcc up to $n=23$, ternary and quaternary fcc up to $n=10$, binary simple cubic up to $n=4$, and the fcc superlattices for $n=2$--10.

The enumerator's structure lists are identical in 118 further cases to those of a separate implementation of the 2008 algorithm, included with the package as a test, for fcc, bcc, simple-cubic, hexagonal and tetragonal parents with two to four elements, with and without label exchange, at all and at fixed compositions. A brute-force implementation working in Cartesian coordinates with the full space group gives identical lists in an additional 64 cases, including hcp, site restrictions and fixed compositions.

Table~\ref{tab:perf} compares this paper's enumerator with \texttt{enumlib}~\citep{enumlib} (commit 6721785, gfortran~16, \texttt{-O3}), its Julia reimplementation \texttt{Enumlib.jl}~\citep{EnumlibJL} (0.5.0), and \texttt{dsenum}~\citep{dsenum} (0.4.4), all on one core of an Apple M2 with 24~GB of memory. At fixed composition, \texttt{enumlib} uses the tree search of Morgan et~al.~\cite{Morgan2017} rather than the hash tables of the 2008 algorithm. Every program writes out every structure with matching counts. We note, however, that in the ternary and quaternary problems \texttt{enumlib} and \texttt{Enumlib.jl} list structures that use \emph{up to} $k$ species as opposed to strictly equal.

The reported times are wall-clock, excluding compilation and, for the Python and Julia codes, start-up (\texttt{enum.x} is a pre-compiled Fortran binary with negligible start-up). Runs of \texttt{enumlib} and \texttt{Enumlib.jl} were stopped after one hour.

With the structures listed as arrays (as opposed to Python objects), \texttt{necklace-enum} is faster across all tests, by a factor of 1.8--88 over the fastest of the alternatives. Listed as Python objects, it is still 3.9--18 times faster than \texttt{enumlib} and 1.4--99 times faster than \texttt{dsenum}. Counting takes 0.06--5.6~s, 2.9--1\,859 times faster than \texttt{dsenum}, and all 4\,592\,213\,143 binary fcc structures with 32 sites are counted in 194~s.

The enumerator's memory stays below 0.22~GB on every problem (Table~\ref{tab:mem})---from 26\,199 structures to 9.2 billion. In our tests, \texttt{enumlib}'s memory grew to 51~GB for the 24:8 problem at $n=32$, and on the 42:6 problem at $n=48$ it was stopped by the operating system at 130~GB. In contrast, \texttt{necklace-enum} listed all 52 million structures in 0.22~GB. \texttt{Enumlib.jl} reached 78~GB for binary fcc at $n=28$, and \texttt{dsenum} stayed below 0.69~GB but listed 7.4--937 times more slowly. Only \texttt{necklace-enum} is both the fastest and approximately flat in memory on every problem.

Figure~\ref{fig:sweep} shows binary fcc over all compositions from 10 to 32 sites. Up to 12 sites \texttt{Enumlib.jl} is faster, yet in absolute terms, every code finishes in hundredths of a second. From 16 sites on, \texttt{necklace-enum} is the fastest, by a factor of 4--140, and lists all 9.2 billion structures at $n=32$ in 12~min with memory below 0.17~GB. The irregular growth in clock time with $n$ occurs because, for square-free $n$, every superlattice has the same cyclic group $G=\Z_n$. In these cases, many superlattices share each word. \texttt{enumlib}'s memory roughly doubles with every added site and passes that of \texttt{necklace-enum} at $n=24$.

\section{Discussion}
\label{sec:disc}
Necklace theory and lexicographic canonical forms more generally have certainly been utilized in crystallography prior to this work~\citep{McLarnan1981,GrauCrespo2007,Adamson2021}. To our knowledge, however, previous methods have not read a non-cyclic group column by column along its longest cycle (determined by the SNF), so that translations act as cyclic shifts and letterwise maps and canonical words are generated as Lyndon words by necklace recursion.

When only the number of structures is needed, Burnside's lemma (attributed to Cauchy and Frobenius) provides a non-enumerative solution, computable essentially by inspection of the group elements themselves (labelings periodic in a smaller cell removed by M\"obius inversion~\cite{Rota1964}). Table~\ref{tab:counts} continues Table~V of Hart and Forcade~\cite{Hart2008} for binary fcc to $n=43$, with the same convention. Terms up to $n=32$ were obtained by running \texttt{necklace-enum}, as well as the Burnside counter. The two agree on mutually computed values. Of note is that neither this sequence nor the one with the two elements distinguished is in the OEIS as of our search in November 2026.

A number of practical scientific benefits arise from the present method.
{\bf i.} The first concerns the question of whether long-period superstructures are ground states. While most familiar binary prototypes are among the 17 fcc derivative structures with up to four sites~\citep{Hart2008,Nelson2012}, long-period phases are not negligible in the experimental canon. For example, CuAu~II~\citep{Johansson1936} and Cu$_3$Pd~\citep{Broddin1986} have 20 to 40 sites per cell. The bixbyite structure, (Mn,Fe)$_2$O$_3$, has 40 atoms in its primitive cell and 80 in its conventional cell~\citep{Dachs1956,aflowProto}. The present method makes computational efforts to search for such large structures tractable---\emph{quaerite et invenietis}.
{\bf ii.} A second benefit is that the present method gives the degeneracy $g$ of each structure as it is listed, including at fixed composition. Degeneracy is a necessary quantity for thermodynamic averages in partial-occupation ensembles~\cite{Yang2016}.
{\bf iii.} Finally, the method provides a compact symmetry-invariant structure key---the canonical word with its superlattice. The utility of such a key extends to possible efficient structure comparison and deduplication by a hash table.

\begin{table}[t]
\centering
\caption{\label{tab:counts}Number of binary fcc (and bcc) derivative structures with $n$ sites per primitive cell, counted up to interchange of the two elements as in~Hart and Forcade~\cite{Hart2008}. Superperiodic structures are excluded. Terms with $n\le32$ were also obtained by complete generation.}
\small
\begin{tabular}{rr@{\qquad}rr}
\toprule
$n$ & Structures & $n$ & Structures\\
\midrule
24 & 19\,335\,101 & 34 & 14\,092\,259\,460\\
25 & 15\,592\,901 & 35 & 22\,729\,159\,252\\
26 & 45\,995\,141 & 36 & 107\,655\,998\,140\\
27 & 82\,823\,587 & 37 & 68\,574\,382\,226\\
28 & 255\,215\,928 & 38 & 244\,773\,229\,078\\
29 & 224\,864\,930 & 39 & 426\,748\,460\,230\\
30 & 1\,311\,471\,651 & 40 & 1\,620\,083\,111\,064\\
31 & 941\,857\,818 & 41 & 1\,186\,714\,437\,249\\
32 & 4\,592\,213\,143 & 42 & 6\,645\,407\,826\,012\\
33 & 5\,925\,530\,526 & 43 & 4\,926\,594\,978\,388\\
\bottomrule
\end{tabular}
\end{table}

\section*{Data availability}

The implementation, \texttt{necklace-enum}, is a Python package (MIT License), installed with \texttt{pip install necklace-enum}. It includes the tests of Section~\ref{sec:results}.
The code, the benchmark scripts and the raw timing and memory logs are available at \url{https://github.com/r-h-taylor/necklace-enum} and archived at Zenodo as version 0.3.4, \href{https://doi.org/10.5281/zenodo.24596148}{doi:10.5281/zenodo.24596148}. All versions are available at \href{https://doi.org/10.5281/zenodo.24330095}{doi:10.5281/zenodo.24330095}.

\section*{Acknowledgments}
The authors thank
Simon Divilov, Hagen Eckert, Paolo De Angelis and Nicholas Anderson
for fruitful discussions.
We acknowledge Auro Scientific, LLC for computational support.

\appendix
\section{Correctness of the pruning}

Here we show that Algorithm~1 produces every structure exactly once, as the smallest word in its orbit. Words are compared letter by letter, which is equivalent to comparing the labelings as strings in column order.

We first show that the pruning never discards a canonical word. Suppose an active comparison $(\pi,j)$ has matched the word on all earlier letters and then finds $\pi(w_t)<w_{t-j}$ at position $t$. The image $\rho^j(\pi(w))$ and the word $w$ then first differ at letter $t-j$, where the image is smaller. Since the letters already placed cannot change, this holds for every completion $w$ of the prefix. Thus, $\rho^j(\pi(w))<w$ for all of them. As a result none of these completions can be the smallest in its orbit, and the branch is eliminated. The same argument holds for a reversed reading that is smaller than the prefix, since its first $t$ letters are already determined. The FKM rule is simply the case $\pi=\mathrm{id}$.

We next show that every canonical word is produced. Let $w$ be the smallest word in the orbit of a labeling that is not periodic in a smaller cell. Then $w$ is a Lyndon word, each of its prefixes is a prenecklace, and FKM reaches $w$ with $p=m$~\citep{Ruskey1992}. Each prefix also satisfies the composition and site checks, as $w$ itself does. Furthermore, no comparison or point-operation test can identify a smaller image along the way, because such an image would constitute a smaller word in the orbit than $w$.

Finally, we show that no structure is produced more than once. The FKM condition $p=m$ accounts for the rotations of $w$, the comparisons $(\pi,j)$ account for every rotation of $\pi(w)$, and the reversed readings account for every spelling of the inverted word. Thus, a word produced by the generator is the smallest in its orbit under translations, label exchange and inversion; \textsc{TestPointOps} of Algorithm 1 extends this to the remainder of $\mathcal{G}$. A word that is invariant under a translation along the long cycle cannot be a Lyndon word, as it is not strictly smaller than its rotations. It is therefore rejected. Invariance under any other translation implies the existence of a translation symmetry smaller than the period of the unit cell. Such a labeling is rejected to avoid double counting. Consequently, no word produced is periodic in a smaller cell.

We are now equipped to make a statement about the degeneracy $g$ of the structure represented by $w$. Each element of $\mathcal{G}$ corresponds to exactly one of the comparisons above. The comparisons that finish equal, plus the identity, are therefore exactly the operations that leave $w$ unchanged. Dividing the order of $\mathcal{G}$ by this count yields the degeneracy.

\newcommand{\Ozolins}{Ozoli{\c{n}}{\v{s}}}
\bibliography{manuscript_arxiv}

\end{document}